# Enhanced Performance of Grafted Diamond/GaN p-n Diodes via Bilayer Interfacial Engineering and Thermal Budget Optimization

Tsung-Han Tsai[1, a)], Xuanyu Zhou[2, a)], Qingxiao Wang[3, a)], Luke Suter[4, a)], Chenyu Wang[1], Aaron Hardy[4], Tien Khee Ng[5], Yang Liu[1], Michael Eller[6], Stephanie Liu[6], Connor S. Bailey[6], Chunbo Zhang[6], Matthias Muehle[4], Jung-Hun Seo[2, b)], Boon S. Ooi[5,7], Katherine Fountaine[6, b)], Vincent Gambin[6, b)], and Zhenqiang Ma[1, b)]

[1]*Department of Electrical and Computer Engineering, University of Wisconsin-Madison, Madison, Wisconsin, 53706, USA*

[2]*Department of Materials Design and Innovation, University at Buffalo, The State University of New York, Buffalo, NY 14260, USA*

[3]*Imaging and Characterization Core Lab, King Abdullah University of Science and Technology (KAUST), Thuwal, 23955-6900, Saudi Arabia*

[4]*Fraunhofer USA Inc, Center Midwest, East Lansing, MI 48824, USA*

[5]*Department of Electrical and Computer Engineering, King Abdullah University of Science and Technology, Thuwal 23955-6900, Saudi Arabia*

[6]*Northrop Grumman Corporation, Redondo Beach, CA 90278, USA*

[7]*Department of Electrical, Computer, and Systems Engineering, Rensselaer Polytechnic Institute, Troy, NY 12180, USA*

[a)] These authors contributed equally to this work.

[b)] Author to whom correspondence should be addressed. Electronic mail: mazq@engr.wisc.edu or vincent.gambin@ngc.com, or katherine.fountaine@ngc.com or junghuns@buffalo.edu

# ABSTRACT

Diamond has attracted significant attention for high-performance electronic devices owing to its exceptional electrical and thermal properties. However, integrating diamond with other wide-bandgap semiconductors remains challenging due to lattice and thermal-expansion mismatches. Although diamond/GaN p-n diodes have previously been demonstrated through semiconductor grafting using an ultrathin $Al_2O_3$ interfacial layer, their performance was limited by significant elemental interdiffusion at the heterointerface and high on-resistance associated with a non-optimized p-type contact, accompanied by relatively low forward current density and pronounced J-V hysteresis. Here, we demonstrate enhanced diamond/GaN p-n diode performance through interfacial engineering using an ultrathin $Al_2O_3/SiN_x$ bilayer and a reduced bonding thermal budget. Compared with our previous work, the fabricated diodes exhibit a higher (22 times) rectification ratio, increased (29 times) forward current density, reduced (40 times) specific on-resistance, and negligible J-V hysteresis. Structural characterization further reveals a more clearly defined diamond/GaN interface with reduced elemental interdiffusion. These results demonstrate the importance of interfacial engineering for improving the performance of grafted diamond/GaN heterojunction devices.

The increasing demand for high-power electronic devices with fast switching capabilities has driven the exploration of ultrawide-bandgap (UWBG) semiconductors, including gallium oxide ($Ga_2O_3$), aluminum gallium nitride (AlGaN), and diamond.[1-4] Among these materials, diamond is a promising candidate for high-power applications owing to its high electron and hole mobilities (~4500 and ~3800 $cm^2$ $V^{-1}$ $s^{-1}$, respectively), high breakdown strength (~10 MV $cm^{-1}$), and excellent thermal conductivity (~2200 W $m^{-1}$ $K^{-1}$).[4-7] Monolithic integration of polycrystalline diamond and GaN has also been demonstrated for complementary FET technology operating at elevated temperatures.[8] Despite advances in diamond unipolar devices, including Schottky barrier diodes (SBDs) and field-effect transistors (FETs), the development of diamond p–n junction diodes remains limited by the difficulty of achieving effective n-type doping in diamond.[9-12] This limitation hinders diamond-based high-power electronics, as bipolar devices can offer higher breakdown voltages and lower reverse leakage currents.[13,14]

Heterogeneous integration of diamond with other wide-bandgap (WBG) semiconductors offers a feasible route toward high-quality p–n diodes. For example, diamond/$Ga_2O_3$ heterojunctions have been investigated through epitaxial growth of $Ga_2O_3$ on diamond.[15,16] However, severe lattice and thermal expansion mismatches make the formation of p-diamond/n-$Ga_2O_3$ junctions through heteroepitaxy challenging. Alternatively, direct atomic layer deposition (ALD) of $Ga_2O_3$ onto p-type diamond has demonstrated promising diode performance, although achieving reliable n-type ohmic contacts on amorphous ALD-$Ga_2O_3$ remains difficult.[11] Diamond/$Ga_2O_3$ heterojunctions have also been formed through direct wafer bonding[17] or transfer of exfoliated $Ga_2O_3$ films onto diamond.[18] Nevertheless, direct wafer bonding may introduce interfacial defects from plasma-assisted surface activation and requires high-vacuum conditions,[19] while van der Waals gaps in transferred $Ga_2O_3$/diamond structures may limit forward current. These challenges highlight the difficulty of forming high-quality diamond-based heterojunctions.

Semiconductor grafting offers an alternative approach for integrating dissimilar semiconductors and has been demonstrated in various heterojunctions.[20-33] A key feature of this technique is the insertion of an ultrathin ALD-deposited interfacial layer that provides double-sided passivation and accommodates lattice and thermal expansion mismatches, enabling low-defect interfaces and efficient carrier tunneling.[20,25,29] Furthermore, previous studies on GaN-on-diamond structures have shown that incorporating a SiN interlayer can reduce thermal boundary resistance, highlighting the importance of interfacial layer engineering.[34]

Recently, p-diamond/n-GaN diodes were demonstrated using semiconductor grafting with an ALD-deposited $Al_2O_3$ interfacial layer and bonding annealing at 350 °C for 3 h.[35] Although $Al_2O_3$ effectively passivates diamond, the $Al_2O_3$/GaN interface may introduce deep-level trap states within the GaN bandgap.[36] Moreover, prolonged annealing resulted in substantial elemental intermixing across the diamond/GaN interface. The Cr/Ni metal stack, serving as both the anode contact and mesa etching mask, may also provide nonoptimal ohmic contact to p-type diamond. Consequently, the previously reported diodes exhibited relatively high on-resistance, pronounced J-V hysteresis, and poor device-to-device uniformity. These limitations underscore the need to optimize interfacial passivation, bonding conditions, and contact metallization to improve diamond/GaN diode performance and uniformity.

In this work, we demonstrate high-performance grafted diamond/GaN p-n diodes through systematic device structure design and process optimizations. First, the diamond/GaN interfacial passivation was improved with an $Al_2O_3/SiN_x$ double layer, in which $Al_2O_3$ and $SiN_x$ serve to passivate the diamond and GaN surfaces, respectively. Second, the thermal annealing conditions for interfacial chemical bonding were optimized to reduce elemental diffusion and minimize intermixing across the diamond/GaN interface to achieve optimal grafting conditions. Third, a Ti/Au/Ti/Ni metal stack was employed as the p-type diamond contact to reduce contact resistance and enhance carrier injection. These optimization measures have led to significantly improved rectification behavior in the diamond/GaN p-n diodes compared with our previous work, including a higher on/off ratio, primarily resulting from an increased forward-bias current, and much more uniform diode performance. These improvements provide important insights into the optimization of diamond/GaN p-n diodes for future high-power applications.

Metal-organic chemical vapor deposition (MOCVD) was employed to grow the $n^-/n^+$-GaN layers on AlN/SiC templates. The epitaxial stack comprises a 90 nm AlN buffer, a 155 nm nitrogen-rich Si-doped n-type GaN layer ($6 \times 10^{19}$ $cm^{-3}$), and a 180 nm nitrogen-rich n-type GaN layer ($8 \times 10^{16}$ $cm^{-3}$). The surface roughness of the top GaN layer was measured to be 1.28 nm by atomic force microscopy (AFM) over a scan area of $5 \times 5$ $μm^2$ (Fig. S1).

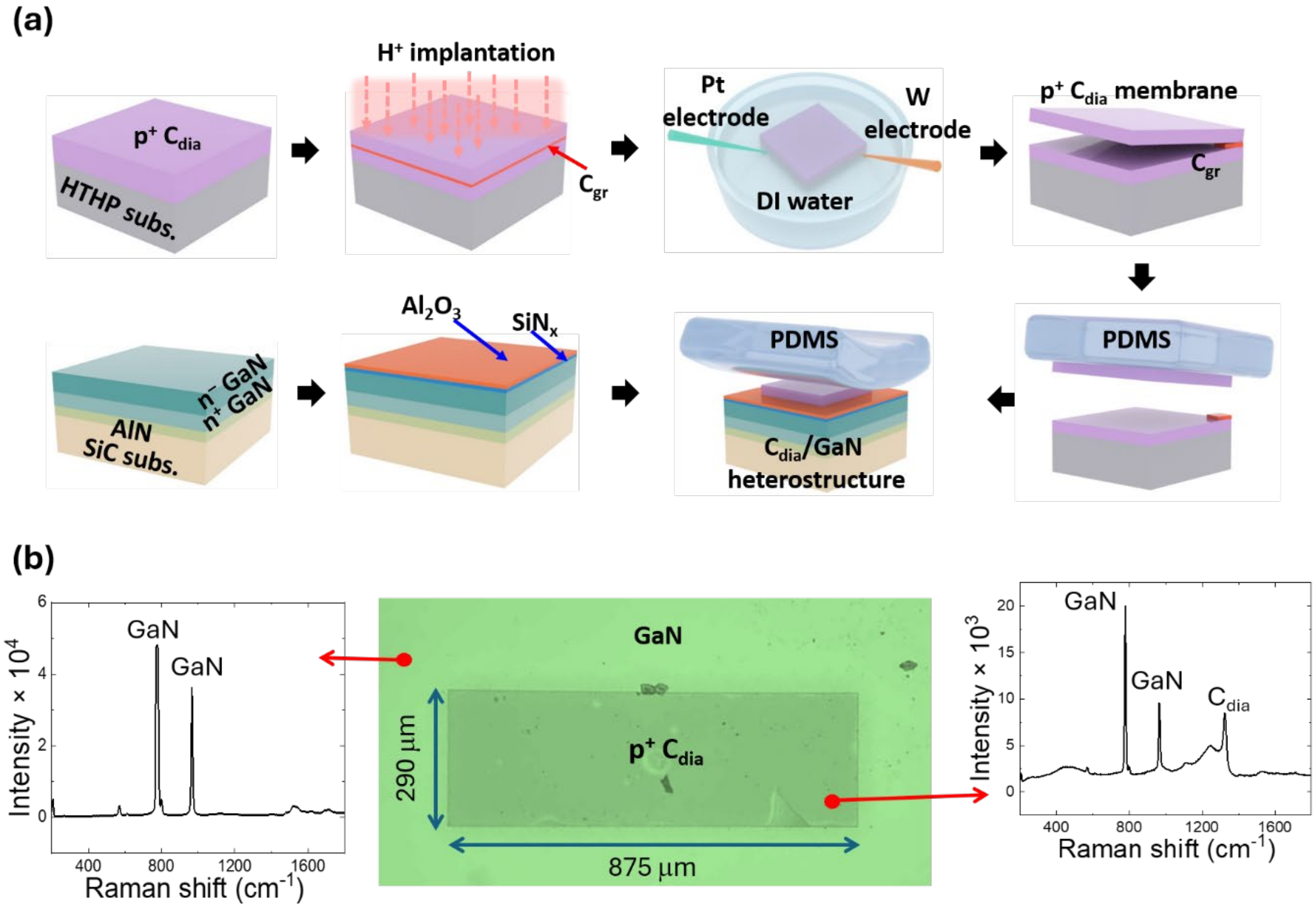

***Figure 1. Fabrication of the diamond/GaN heterostructure.*** *(a) Schematic illustration of the process flow for diamond/GaN heterostructure fabrication. (b) Optical microscope image of the grafted diamond/GaN heterostructure, along with Raman spectra obtained from the GaN substrate (left) and the top diamond layer (right). The single-crystalline nature of diamond and GaN is confirmed by the Raman spectra. Note that single-crystalline diamond (SCD) and $sp^2$-bonded graphitic carbon are labeled as $C_{dia}$ and $C_{gr}$, respectively.*

A 5.67 μm-thick boron-doped ($\sim 5 \times 10^{20}$ $cm^{-3}$) $p^+$-diamond layer was epitaxially grown on a (100)-oriented CVD intrinsic diamond wafer via microwave plasma chemical vapor deposition (MPCVD) for 1 hour. The sheet resistance of the $p^+$-diamond is 18.14 Ω/□, with a resistivity of $1.03 \times 10^{-2}$ Ω·cm. Chemical-mechanical polishing (CMP) reduced the surface roughness to 0.15 nm, with approximately 162 ± 36 nm removed (Fig. S2). Additional growth and polishing details are reported elsewhere.[35,37,38]

The fabrication of the diamond/GaN heterojunction, shown in Fig. 1(a), begins with the preparation of a transferable single-crystalline diamond nanomembrane (SCD NM).[35] Hydrogen ion implantation was performed at 225 keV with a dose of $2×10^{17}$ $cm^{-2}$ at room temperature in the Michigan Ion Beam Lab on a patterned $p^+$ epilayer ($C_{dia}$) that was grown on a commercial electronic-grade, 2° off-cut (100)-oriented diamond wafer (Fig. S3a), creating an approximately 50-nm- thick, highly concentrated hydrogen-containing graphitic carbon ($C_{gr}$) layer located ~1.53 μm beneath the diamond surface. Electrochemical (EC) etching was then conducted in deionized (DI) water under an applied voltage of 80 V, using platinum (Pt) and tungsten (W) electrodes positioned at opposite corners of the patterned and selected SCDs to etch away the $C_{gr}$ layer. The oxidizing species generated during water electrolysis, such as hydroxyl radicals (-OH) and atomic oxygen (O-), preferentially attack the hydrogen-rich, defect-dense implanted layer. The resulting volatile carbon oxides (CO and $CO_2$) dissolve into the DI water, leading to the gradual removal of the defected sacrificial layer and the release of a freestanding SCD ($C_{dia}$) NM. After the release of the SCD NM, the backside surface of the NM exhibited a roughness of 0.59 nm (Fig. S3b). The EC process is monitored, as shown in Fig. S3c.

Meanwhile, the GaN substrate was cleaned using an RCA procedure. Immediately afterward, a sub-nanometer ALD-$SiN_x$ layer (~0.1 nm) was deposited using a custom-integrated Ultratech/Cambridge Nanotech Savannah S200 ALD system. A total of 7 $SiN_x$ cycles (0.015 nm/cycle) were deposited using tris(dimethylamino)silane (TDMASI) as the precursor at 300 °C. Subsequently, an additional passivation layer of ALD-$Al_2O_3$ (~0.4 nm) was deposited on top of the $SiN_x$ layer using the same system. The $Al_2O_3$ (0.1 nm/cycle) was deposited using trimethylaluminum (TMA) and $H_2O$ vapor at 200 °C for 4 cycles.

After preparing the GaN substrate, the separated SCD NM was picked up and transferred onto the GaN epilayer. A grafted diamond/$Al_2O_3$/$SiN_x$/GaN heterostructure with a chemically bonded interface was then formed through thermal annealing at 200 °C for 1 hour. The reduced annealing temperature and time were used to minimize elemental diffusion across the diamond/GaN interface. Figure 1 (b) shows an optical image of the completed diamond/GaN heterostructure, along with the corresponding Raman spectra. The Raman spectra acquired from the diamond NM confirm the single crystallinity of the grafted diamond NM (Fig. S4b). The detailed schematic of the grafted diamond/GaN heterostructure is also shown in Fig. S4a.

Circular diamond/GaN p-n diodes were fabricated as illustrated in Fig. 2(a). The fabrication began with the deposition of anode metals onto the grafted SCD NM. A Ti/Au/Ti/Ni metal stack (20/80/20/150 nm) was deposited to form the anode contact, with the Ti/Au bilayer serving as the p-type ohmic contact to the SCD and the upper Ti/Ni layers acting as a hard mask for subsequent etching. Self-aligned mesa isolation was then realized through a two-step dry-etching process, in which the SCD and $n^-$-GaN layers were sequentially etched using $O_2$/$CF_4$ and $BCl_3$/$Cl_2$/Ar plasmas, respectively. After exposing the underlying $n^+$-GaN contact layer, a Ti/Al/Ti/Au metal stack (20/100/45/100 nm) was deposited to form the cathode contact. The detailed mask layout and a comparison of the device structures and fabrication processes between this work and our previously reported diamond/GaN p-n diodes[35] are provided in Fig. S5a. Figures 2(b) and 2(c) show the schematic structure and optical image of the fabricated diamond/GaN p–n diodes, respectively, while Fig. S5(b) presents the diode array with corresponding device labels.

The electrical characteristics of the diamond/GaN p-n diodes were characterized using a Keithley 4200 Semiconductor Parameter Analyzer. Figure 2(d) presents the current density-voltage (J-V) characteristics of a representative diode (device H in Fig. S5c), with the forward (-5 V to +6 V) and reverse (+6 V to -5 V) voltage sweeps overlaid for comparison. The nearly identical

J-V characteristics obtained from the two sweep directions indicate negligible hysteresis, suggesting reduced charge trapping at the heterointerface compared with our previously reported diamond/GaN diodes.[35] The ideality factor of device H was extracted from the J-V characteristics [Fig. S6(a)], with a minimum value of 1.46 obtained from the bias-dependent analysis [Fig. S6(b)]. The diode exhibits a high rectification ratio of $1.86 \times 10^{6}$ at ±5 V and a low reverse leakage current density of $1.65 \times 10^{-7}$ A/$cm^2$ at −5 V [Fig. 2(d)]. The specific on-resistance ($\mathrm{R}_{on,sp}$), extracted at +5 V, and the turn-on voltage ($V_{on}$), determined from the linear-scale J-V characteristics, are 8.77 $\Omega \cdot cm^2$ and 2.28 V, respectively. Improved device uniformity compared with our previous work[35] is demonstrated by the negligible hysteresis observed in three additional representative diodes (Fig. S7), together with the J-V characteristics of all eleven functional diodes and the corresponding statistical analysis (Fig. S8). These results reveal consistent rectification behavior and relatively uniform $V_{on}$ and $\mathrm{R}_{on,sp}$ values across fabricated devices.

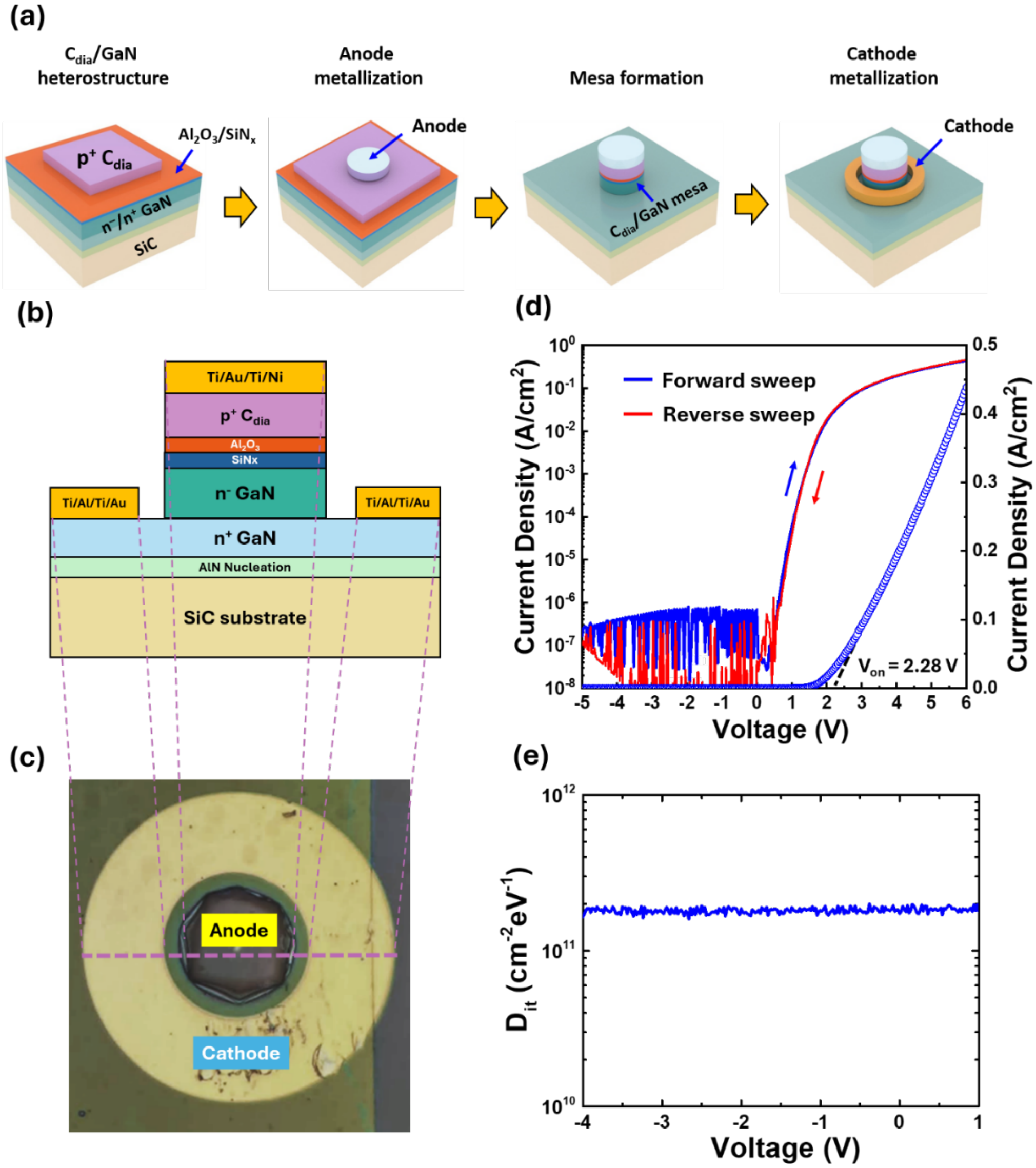

***Figure 2. Fabrication and characterization of diamond/GaN p-n diodes.*** *(a) Schematic illustration of the diamond/GaN diode fabrication process. (b) Schematic view of the fabricated diamond/GaN p-n diode. (c) Optical microscope image of a circular diamond/GaN p-n diode. (d) Measured current density versus bias voltage (J-V) characteristics of a typical diode plotted on logarithmic (left y-axis) and linear (right y-axis) scales. The arrows indicate the voltage sweep directions. (e) Interface state density ($D_{it}$) of the diode calculated from capacitance measurements at 10 kHz and 5 MHz (see also Fig. S9).*

Capacitance-voltage (C-V) measurements were also performed over a range of frequencies to evaluate the quality of the grafted diamond/GaN heterojunction. The C-V characteristics of three representative diodes are presented in Fig. S9. The small frequency dispersion observed indicates a low interface state density ($D_{it}$) achieved by employing the $Al_2O_3/SiN_x$ bilayer as the passivation layer. The $D_{it}$ of device H was calculated using the high-low frequency C-V method,[39-41] with the calculation details provided in the supplementary material. A low $D_{it}$ of $1.74 \times 10^{11}$ $cm^{-2} \cdot eV^{-1}$ was extracted at 0 V using low and high frequencies of 10 kHz and 2 MHz, respectively, as shown in Fig. 2(e).

The performance metrics of representative diodes from this work and our previous study[35] are summarized in Table 1, with additional details provided in Table S1. The present diodes exhibit a 22-fold increase in rectification ratio at ±5 V, a 29-fold increase in forward current density at +5 V, a 40-fold reduction in specific on-resistance at +5 V, and a decrease in ideality factor from 1.55 to 1.46. Furthermore, the significantly reduced J-V hysteresis, particularly under reverse bias (Fig. S10), suggests suppressed charge trapping, potentially associated with the modified $Al_2O_3/SiN_x$ interfacial layers.

**Table 1.** Summary of the key diode parameters measured from the diamond/GaN p-n diode of this work in comparison to our previous work[35].

| Rectification factor @ ±5 V | $V_{on}$ (V) | Current Density @ -5 V ($A/cm^2$) | Current Density @ +5 V ($A/cm^2$) | $R_{on}$ ($\Omega \cdot cm^2$) | $D_{it}$ @ 0 V ($cm^{-2} \cdot eV^{-1}$) | Ref. |
| --- | --- | --- | --- | --- | --- | --- |
| $8.56 \times 10^4$ | 3.80 | $1.25 \times 10^{-7}$ | $1.07 \times 10^{-2}$ | $3.54 \times 10^2$ | $3.14 \times 10^{11}$ | 35 |
| $1.86 \times 10^6$ | 2.28 | $1.65 \times 10^{-7}$ | $3.07 \times 10^{-1}$ | $8.77 \times 10^0$ | $1.74 \times 10^{11}$ | This work |

The reduced ideality factor is partly attributed to the lower $D_{it}$ [Fig. 2(e)], resulting from improved interfacial passivation by the $Al_2O_3/SiN_x$ bilayer, where $SiN_x$ and $Al_2O_3$ passivate the GaN and diamond surfaces, respectively.[42,43] The Ti/Au anode contact is expected to reduce contact resistance, but this alone may not fully explain the enhanced forward current density. Therefore, high-angle annular dark-field scanning transmission electron microscopy (HAADF-STEM) was performed on an electrically characterized diode to further investigate the diamond/GaN heterointerface (Fig. S11).

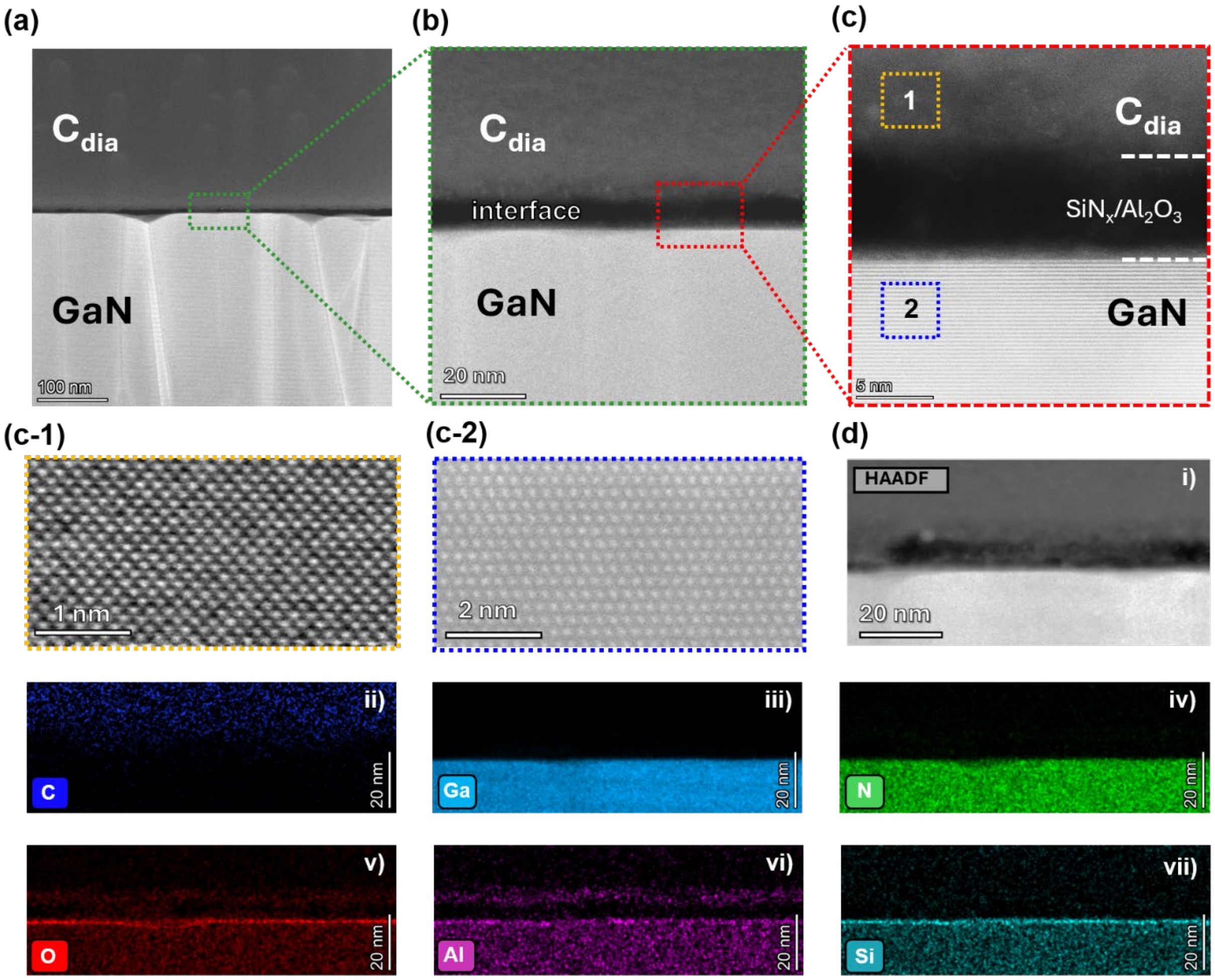

***Figure 3.*** *HAADF-STEM and EDS analysis of the grafted diamond/GaN heterointerface. (a) Low-magnification HAADF-STEM image showing the interfacial uniformity over a micrometer-scale*

*region. (b) Magnified view of the interfacial region highlighted in (a). (c) High-resolution image of the region shown in (b), with (c-1) and (c-2) showing atomic-resolution views of the diamond and GaN lattices, respectively. (d) Elemental mapping across the diamond/GaN heterointerface: (i) HAADF-STEM image and (ii-vii) elemental distributions of C, Ga, N, O, Al, and Si, respectively. Note that $C_{dia}$ is used to label single-crystalline diamond to distinguish it from $sp^2$-bonded carbon ($C_{gr}$).*

Figure 3(a) presents a low-magnification HAADF-STEM image of the diamond/GaN bonding interface, revealing a relatively flat and continuous interface without observable voids or structural defects. The higher-magnification and atomic-resolution images in Figs. 3(b) and 3(c), respectively, reveal a distinct interfacial region broader than the nominal 0.5-nm-thick $Al_2O_3/SiN_x$ bilayer. This interfacial broadening may result from thermal annealing (200 °C for 1 h) and subsequent fabrication processes, such as plasma etching, consistent with similar observations in previously reported grafted heterostructures.[27,29,35]

Elemental energy-dispersive X-ray spectroscopy (EDS) mapping [Fig. 3(d)] and corresponding line profiles (Fig. S12) reveal the spatial distributions of C, Ga, N, O, Al, and Si across the diamond/GaN heterointerface. The distinguishable elemental distributions of diamond and GaN [Figs. 3(d)(ii)–(iv)] indicate a well-defined boundary between the two materials. Compared with our previous work,[35] which exhibited pronounced elemental interdiffusion into both diamond and GaN [Fig. S13(a)], the present heterostructure shows a more clearly defined interface [Fig. S13(b)]. Furthermore, EDS mapping [Figs. 3(d)(v) and 3(d)(vi)] and corresponding line profiles (Fig. S12) reveal that O and Al are predominantly confined near the interface. These observations suggest that the interfacial broadening beyond the nominal 0.5-nm-thick $Al_2O_3/SiN_x$ bilayer is associated with localized redistribution and intermixing of O- and Al-containing species, rather than extensive diffusion into diamond and GaN.

Figures 3(d)(v)-(vii) show concentrated O, Al, and Si signals near the diamond/GaN interface on the GaN side. Their coexistence within a narrow interfacial region (<1 nm) suggests possible formation of O-, Al-, and Si-related bonds, potentially including Ga-O, Al-O, Si-O, Ga-Si, and Si-N bonds. Such bonding configurations may contribute to GaN surface passivation, consistent with the relatively low $D_{it}$ extracted from C-V measurements [Fig. 2(e)]. Additionally, O-related bonding may contribute to diamond surface passivation without substantial Si and N diffusion into diamond. Compared with our previous work[35] (350 °C for 3 h), the reduced bonding thermal budget (200 °C for 1 h) may have suppressed elemental interdiffusion, preserving a more clearly defined diamond/GaN interface. Moreover, the incorporation of Si through the ALD-deposited $SiN_x$ layer may inhibit O and Al diffusion into GaN, as suggested by previous studies[44,45] and qualitatively supported by the STEM-EDS observations.

In our previous work[35], substantial elemental interdiffusion was observed across the diamond/GaN heterointerface (Fig. S13a), with Al, O, Ga, and N penetrating deeply into the diamond region and C, Al, and O extending into the GaN region. While Al and Ga may occupy substitutional lattice sites in diamond and introduce relatively shallow electronic states, O- and N-related defects have been reported to introduce deep-level states within the diamond bandgap, with energy levels approximately 2.6 eV below the conduction band minimum for O[46] and 1.7-2.2 eV for N[47]. These deep-level defects may act as recombination centers, thereby reducing the minority-carrier lifetime in diamond. According to minority-carrier diffusion theory,[48] the increased recombination associated with these defects could suppress carrier transport across the diamond/GaN heterojunction, contributing to the reduced forward current density observed in our previous diodes (Fig. S14a). In contrast, the substantially reduced penetration of O into diamond and the suppressed intermixing of N with diamond observed in this work may decrease the concentration of recombination-active defects in the diamond region (Fig. S14b). The resulting reduction in carrier recombination could facilitate carrier transport across the heterointerface, thereby contributing to the significantly enhanced forward current density.

In this work, we demonstrated substantially improved grafted diamond/GaN p-n diodes through interfacial engineering using an ultrathin ALD-deposited $Al_2O_3/SiN_x$ bilayer and a reduced bonding thermal budget. The fabricated diodes exhibit a high rectification ratio of $1.86 \times 10^6$ at ±5 V, a low $R_{on,sp}$ of 8.77 $\Omega \cdot cm^2$, and a low extracted $D_{it}$ of $1.74 \times 10^{11}$ $cm^{-2} \cdot eV^{-1}$. Compared with our previously reported diamond/$Al_2O_3$/GaN p-n diodes, the present devices demonstrate significantly enhanced rectification ratio (22 times), increased (29 times) forward current density, reduced (40 times) $R_{on,sp}$, improved device uniformity, and negligible J-V hysteresis. Furthermore, STEM analysis reveals a more clearly defined diamond/GaN heterointerface with substantially suppressed elemental interdiffusion, particularly the penetration of O and N into the diamond region. The enhanced device performance is attributed to improved interfacial passivation, suppressed elemental interdiffusion, and optimized p-type contact characteristics. These findings highlight the importance of interfacial engineering in enhancing the electrical performance of grafted diamond/GaN heterojunctions, providing a promising approach toward high-performance wide-bandgap electronic devices.

The work was supported by the Defense Advanced Research Projects Agency (DARPA) UWBGS program under contract No. 140D04-24-C-0061. The views, opinions, and/or findings expressed are those of the authors and should not be interpreted as representing the official views or policies of DARPA or the U.S. Government.

**Supplementary Information**

# Enhanced Performance of Grafted Diamond/GaN p-n Diodes via Bilayer Interfacial Engineering and Thermal Budget Optimization

Tsung-Han Tsai[1, a)], Xuanyu Zhou[2, a)], Qingxiao Wang[3, a)], Luke Suter[4, a)], Chenyu Wang[1], Aaron Hardy[4], Tien Khee Ng[5], Yang Liu[1], Michael Eller[6], Stephanie Liu[6], Connor S. Bailey[6], Chunbo Zhang[6], Matthias Muehle[4], Jung-Hun Seo[2, b)], Boon S. Ooi[5,7], Katherine Fountaine[6, b)], Vincent Gambin[6, b)], and Zhenqiang Ma[1, b)]

[1]*Department of Electrical and Computer Engineering, University of Wisconsin-Madison, Madison, Wisconsin, 53706, USA*

[2]*Department of Materials Design and Innovation, University at Buffalo, The State University of New York, Buffalo, NY 14260, USA*

[3]*Imaging and Characterization Core Lab, King Abdullah University of Science and Technology (KAUST), Thuwal, 23955-6900, Saudi Arabia*

[4]*Fraunhofer USA Inc, Center Midwest East Lansing, MI 48824, USA*

[5]*Department of Electrical and Computer Engineering, King Abdullah University of Science and Technology, Thuwal 23955-6900, Saudi Arabia*

[6]*Northrop Grumman Corporation, Redondo Beach, CA 90278, USA*

[7]*Department of Electrical, Computer, and Systems Engineering, Rensselaer Polytechnic Institute, Troy, NY 12180, USA*

[a)] These authors contributed equally to this work.

[b)] Author to whom correspondence should be addressed. Electronic mail: mazq@engr.wisc.edu or vincent.gambin@ngc.com, or katherine.fountaine@ngc.com or junghuns@buffalo.edu

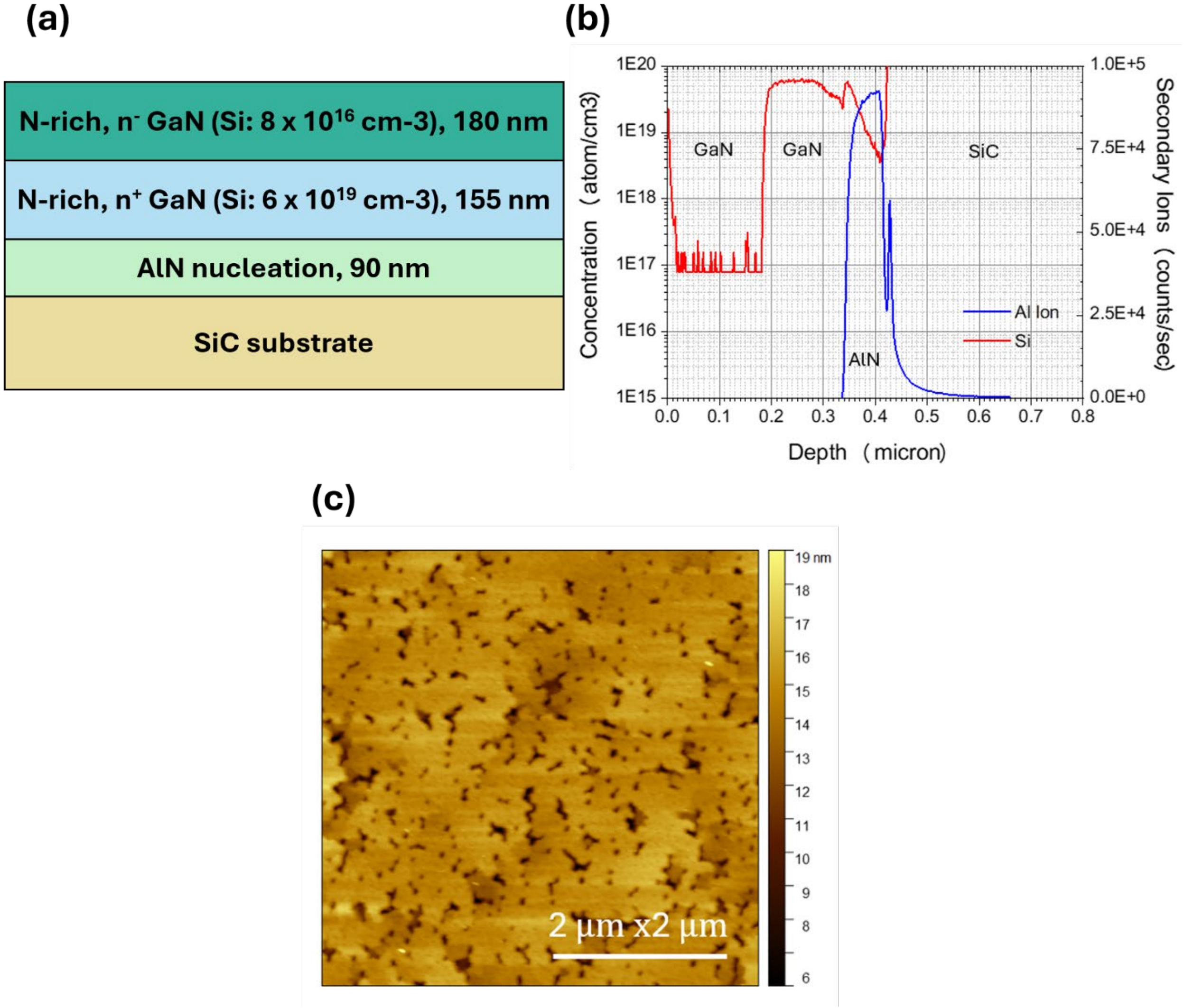

***Fig. S1.*** *Epitaxial structure and characterization of the n-GaN sample. (a) Schematic illustration of the n-GaN epitaxial structure grown on a SiC substrate. (b) Secondary ion mass spectrometry (SIMS) depth profiles of Si and Al of the GaN epi substrate. (c) Atomic force microscopy (AFM) image of the n- GaN surface over a* $5 \times 5$ $\mu m^2$ *scan area, showing a root-mean-square (RMS) roughness of 1.28 nm.*

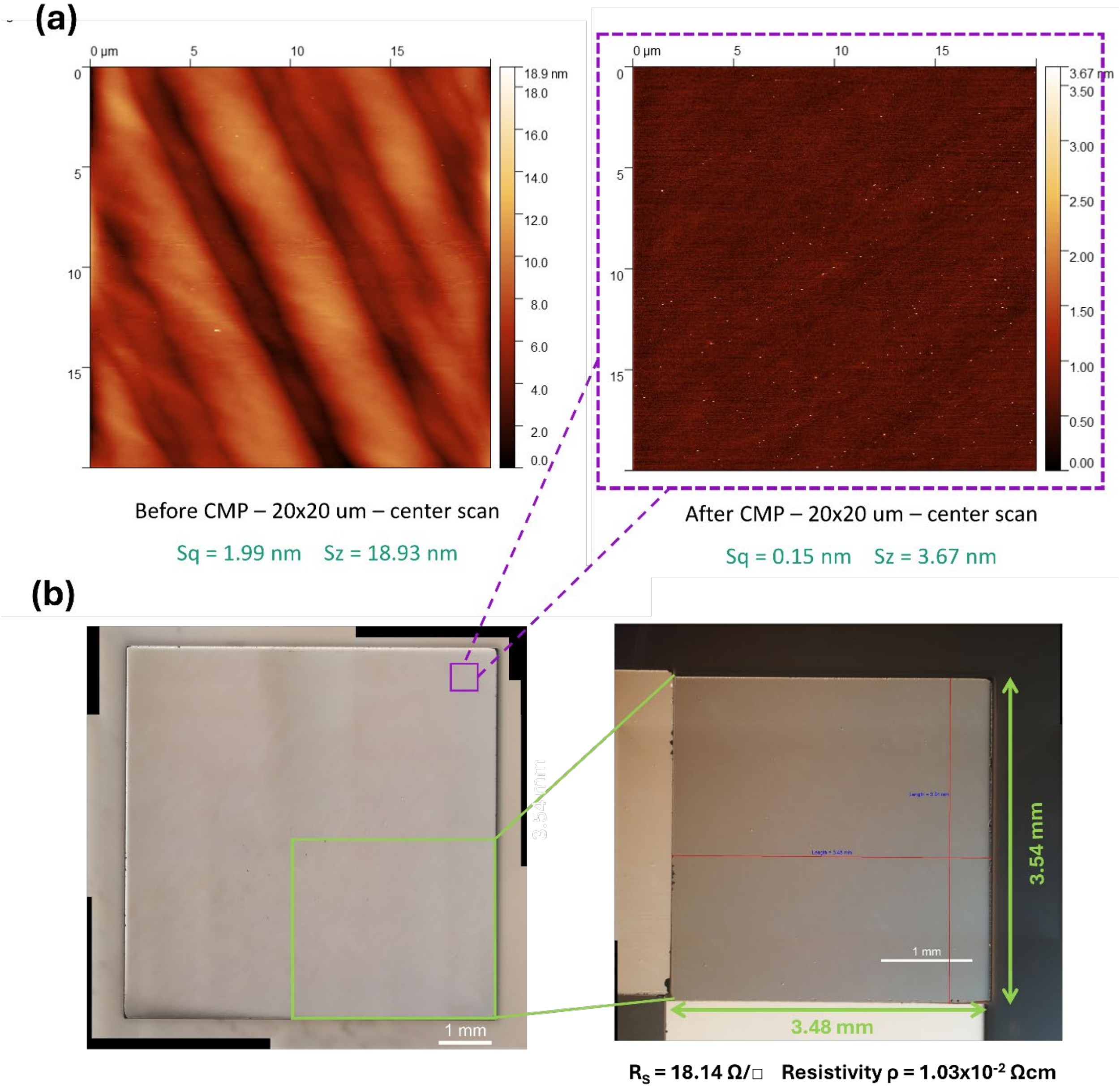

***Fig. S2.*** *Surface morphology and optical microscopy images of $p^+$- (100) diamond before and after chemical mechanical polishing (CMP). (a) AFM images of $p^+$-diamond grown on a diamond substrate before (left) and after (right) 11.5 h of CMP, acquired over a 20 × 20 $μm^2$ scan area. The RMS roughness decreased from 1.99 nm to 0.15 nm after CMP. (b) Optical microscopy images of $p^+$-diamond after CMP, before (left) and after (right) dicing.*

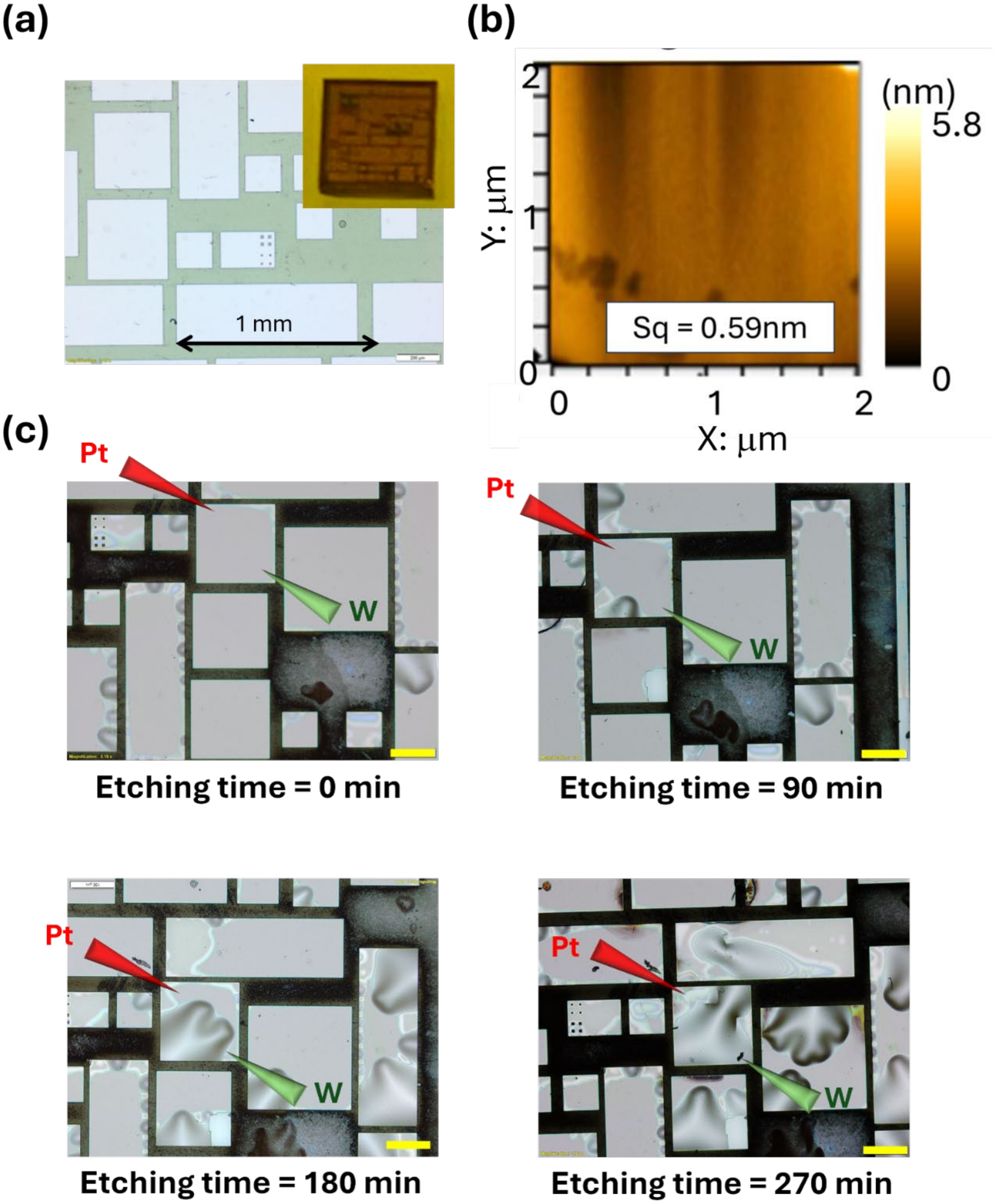

***Fig. S3.*** *Preparation of the single-crystalline diamond nanomembrane (SCD NM). (a) Partial image of the patterned $p^+$/i- diamond sample prepared for hydrogen ion implantation. The inset shows the image of the sample of 3.48 mm x 3.54 mm. (b) AFM image of the backside surface of the released SCD NM. (c) Optical microscopy images monitoring the electrochemical (EC) etching process, showing the gradual detachment of the diamond nanomembrane with increasing etching time.*

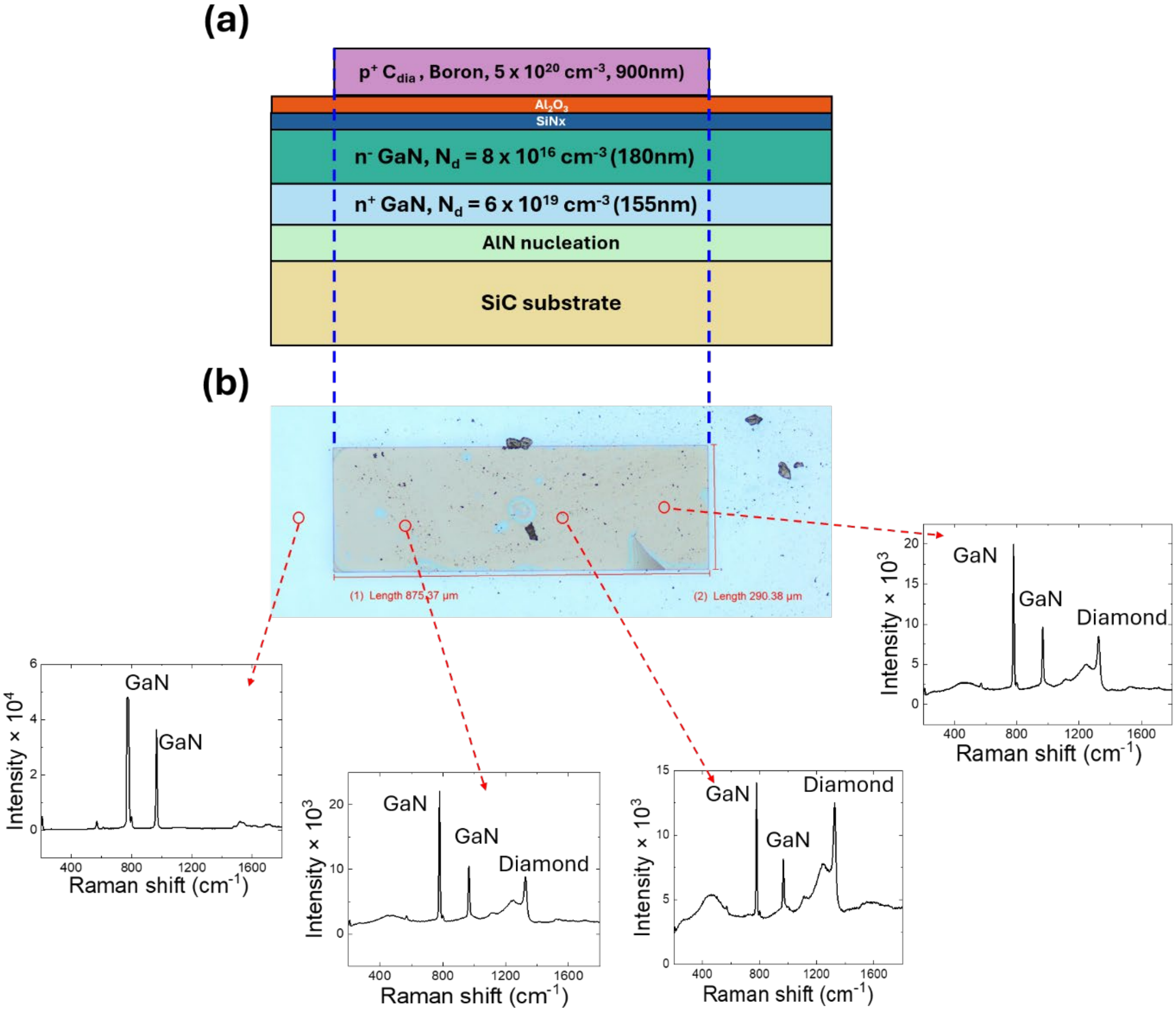

***Fig. S4.*** *Structural schematic and Raman characterization of the grafted diamond/GaN heterostructure. (a) Schematic illustration of the grafted diamond/GaN heterostructure. (b) An optical microscopy image of the fabricated diamond/GaN heterostructure, along with Raman spectra acquired at different locations on the sample.*

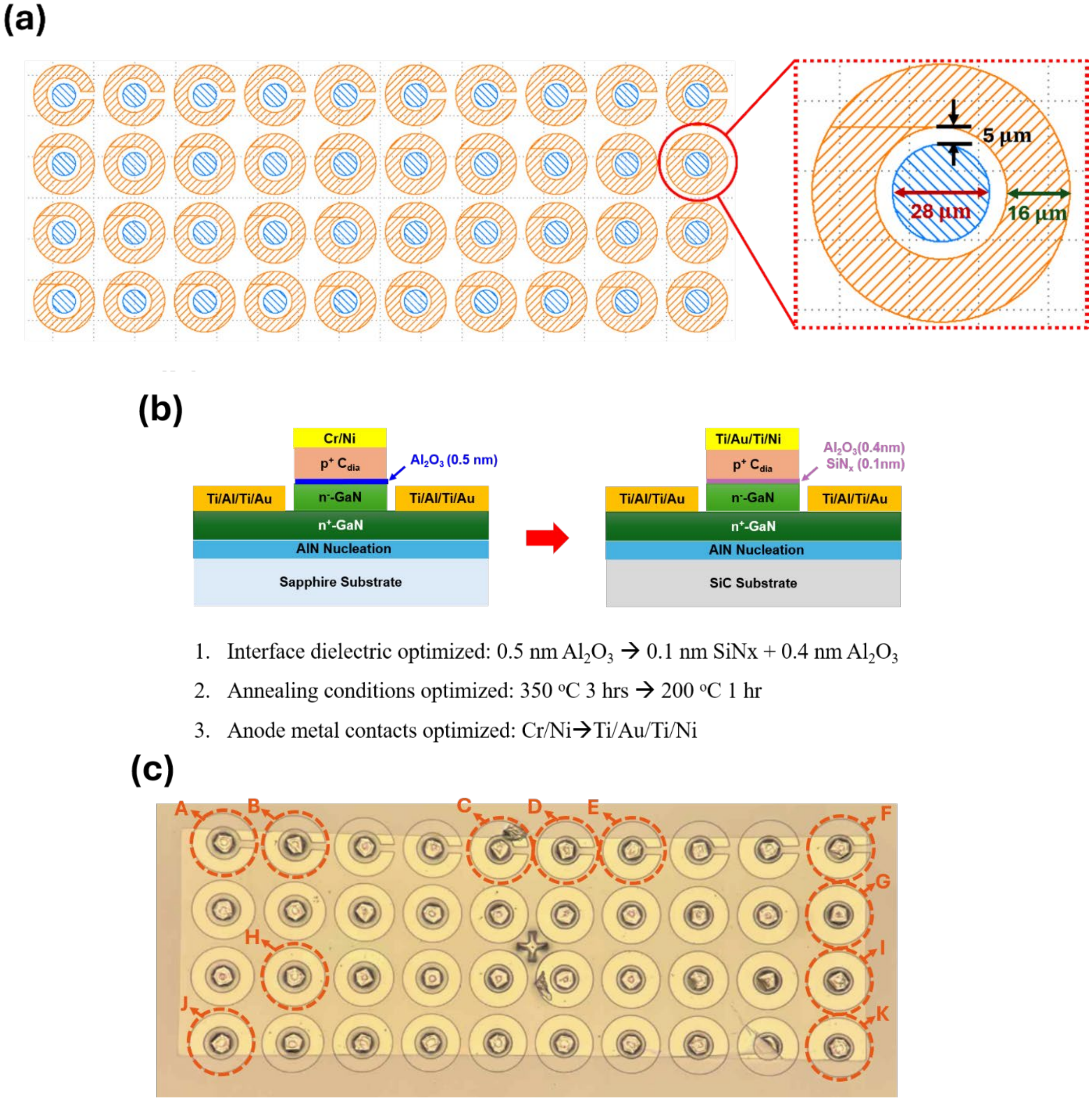

***Fig. S5.*** *Fabrication details and device layout of the grafted diamond/GaN p-n diodes. (a) Detailed mask layout of the diode array, with an enlarged view showing the dimensions of an individual diode. (b) Schematic illustrations highlighting the key fabrication optimizations compared with our previous work[1]. (c) Optical microscopy image of the fabricated diode array, showing eleven functional devices (A-K) enabled by the increased lateral dimensions of the released SCD NM that is transferred to GaN.*

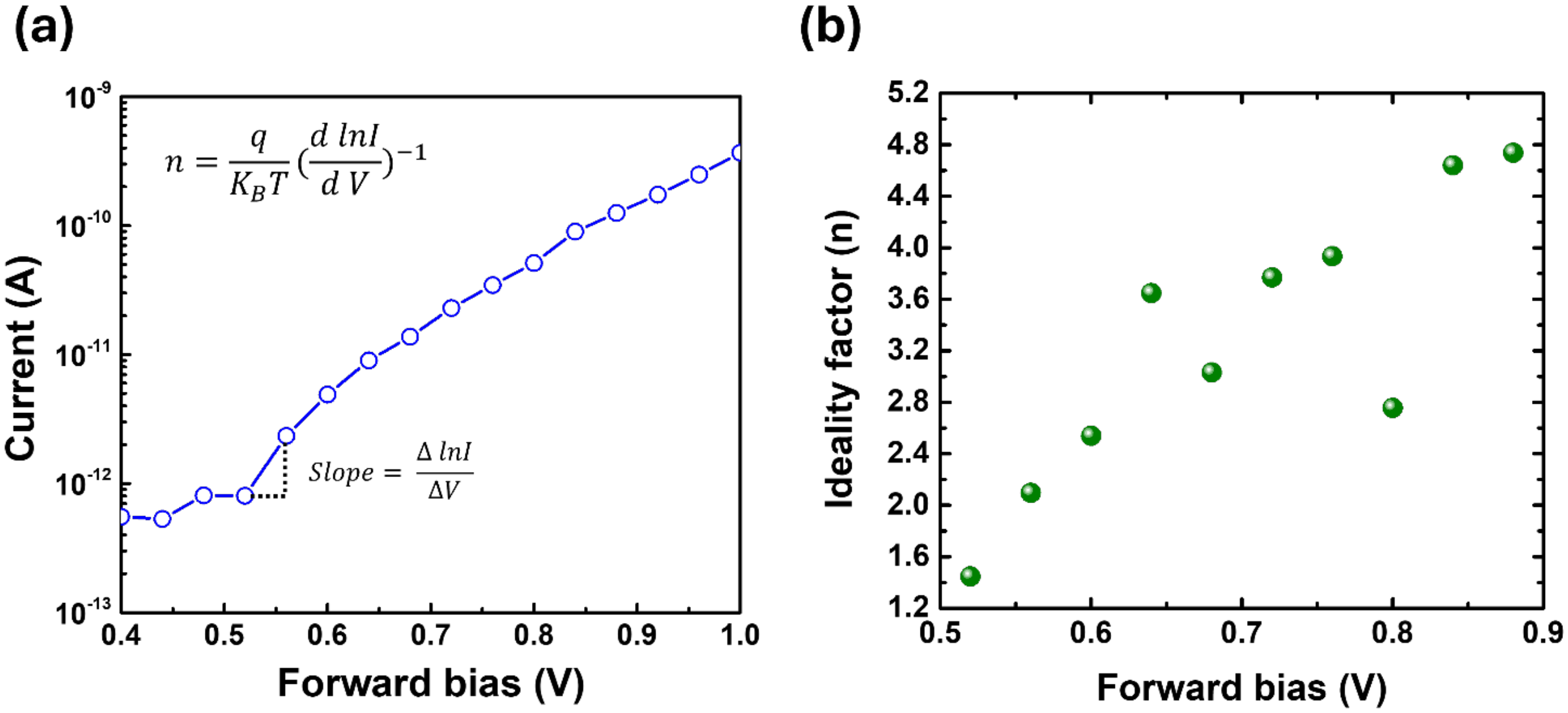

***Fig. S6.*** *Extraction of the bias-dependent ideality factor of the grafted diamond/GaN p-n diode. (a) Semilogarithmic current density-voltage (J-V) characteristics of device H under low forward bias. (b) Ideality factor as a function of forward bias, extracted from the slope of the semilogarithmic J-V curve in (a) using the equation shown in the figure.*

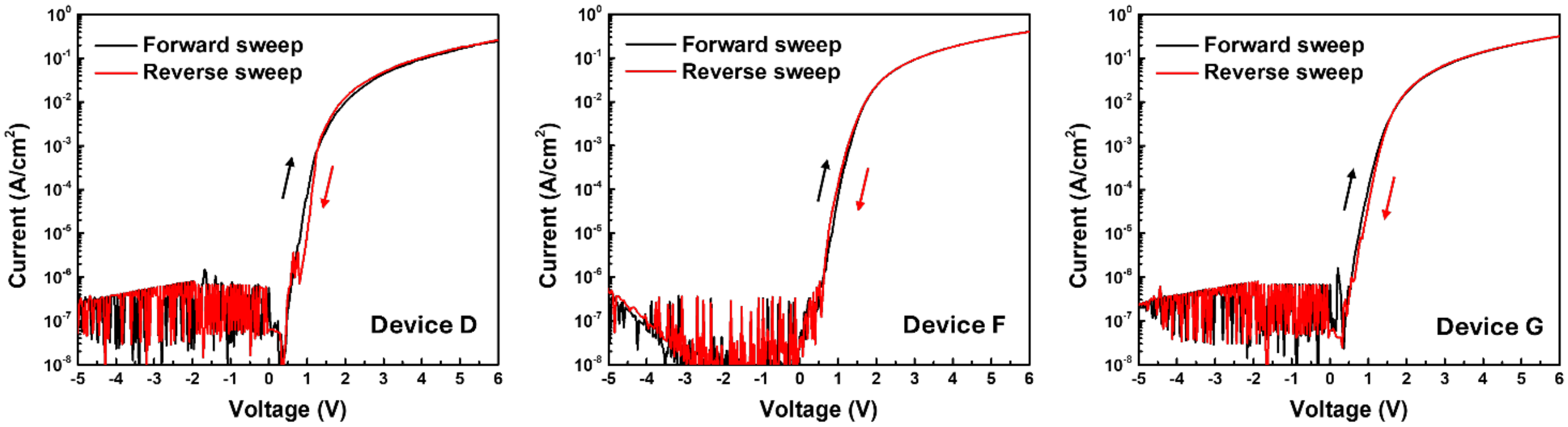

***Fig. S7.*** *J-V characteristics of three additional representative grafted diamond/GaN p-n diodes, demonstrating good device-to-device uniformity and negligible hysteresis.*

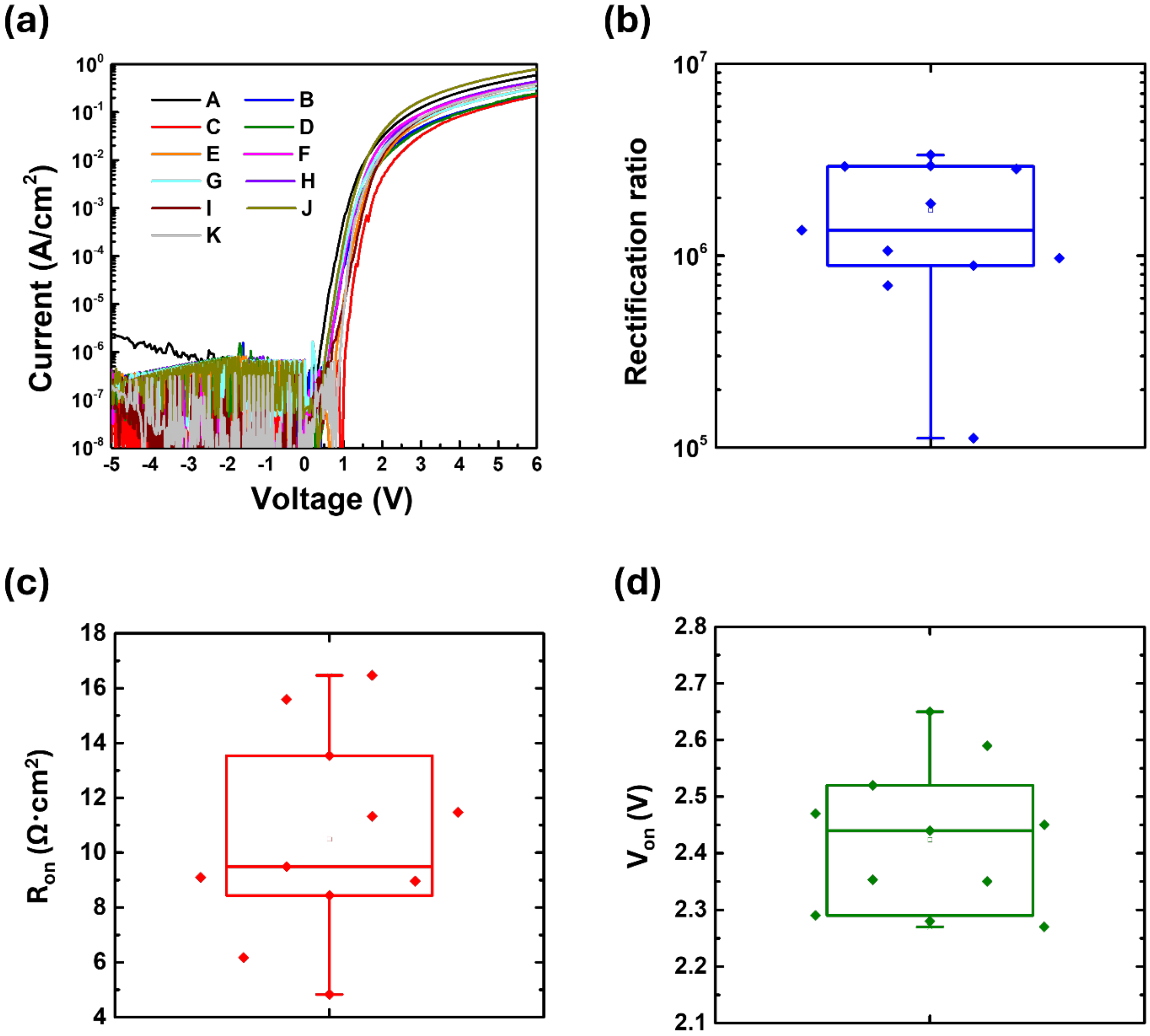

***Fig. S8.*** *Statistical analysis of the electrical characteristics of the grafted diamond/GaN p-n diodes. (a) J-V characteristics of all eleven functional diodes. Box plots showing the distributions of (b) rectification ratio at ±5 V, (c) specific on-resistance (*$R_{on,sp}$*), and (d) turn-on voltage (*$V_{on}$*) for the eleven devices.*

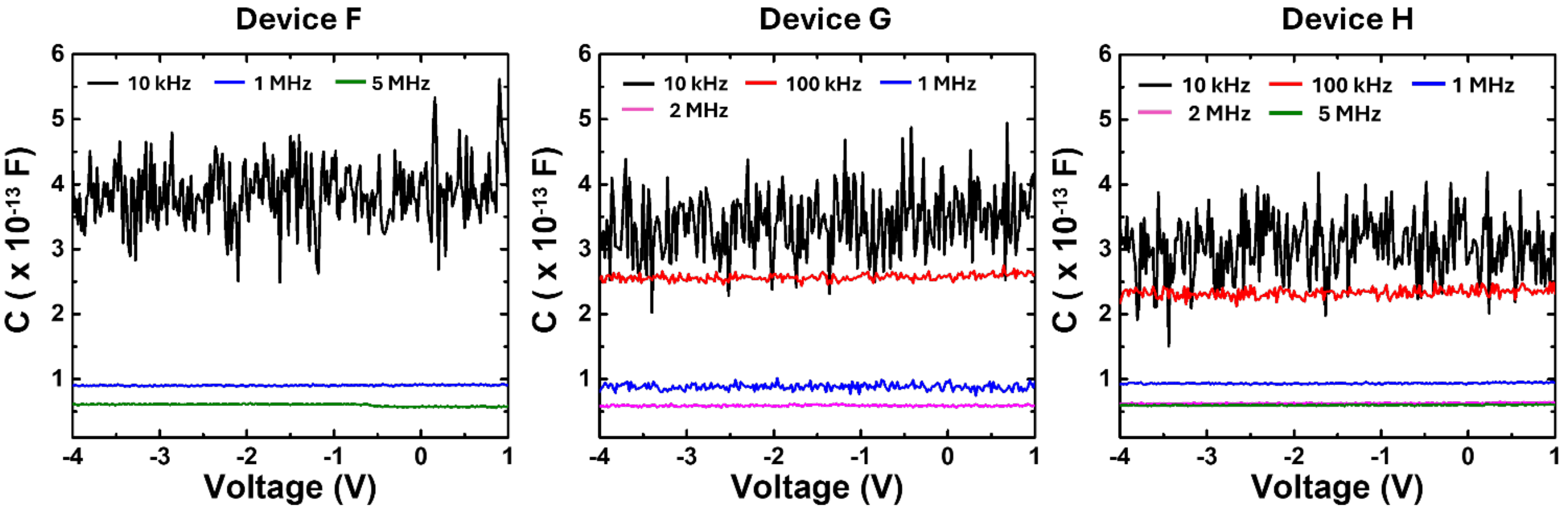

***Fig. S9.*** *Measured frequency-dependent C-V characteristics of three representative grafted diamond/GaN p-n diodes measured at different frequencies.*

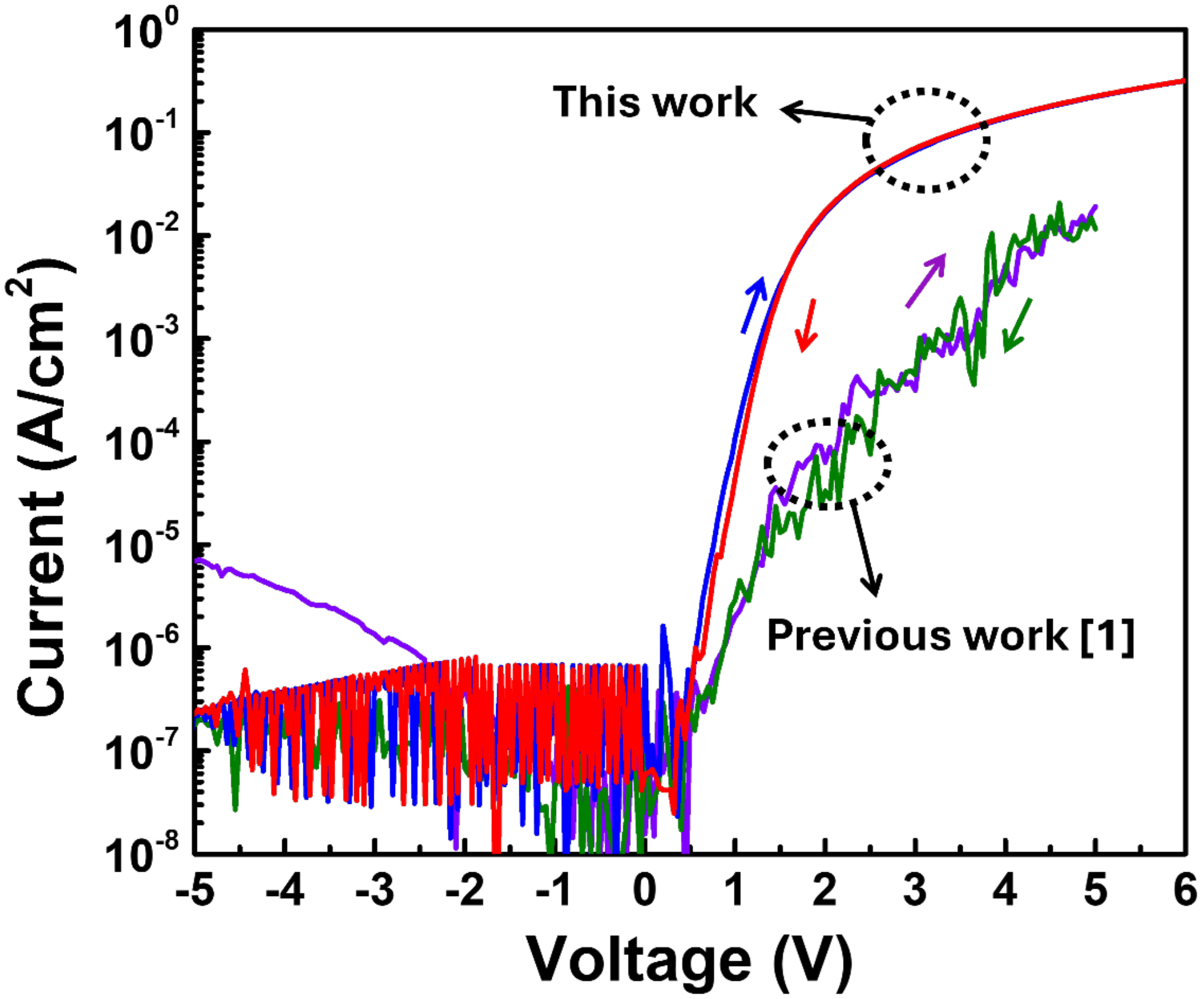

***Fig. S10.*** *Comparison of the bidirectional J-V characteristics of the grafted diamond/GaN p-n diodes in this work and our previous work*[1]*. The previously reported diode exhibited pronounced hysteresis in the reverse-bias region, whereas the diode demonstrated in this work shows negligible hysteresis, indicating improved electrical stability.*

***Table S1.*** *Comparison of the electrical performance of representative grafted diamond/GaN p-n diodes from the present study and our previous work*[1].

| Device | Rectification factor (±5 V) | $V_{on}$ (V) | Reverse Current Density @ -5V ($A/cm^2$) | Forward Current Density @ +5V ($A/cm^2$) | $R_{on,sp}$ ($\Omega \cdot cm^2$) | Ref. |
| --- | --- | --- | --- | --- | --- | --- |
| $A_{pre}$ | $8.56 \times 10^{4}$ | 3.80 | $1.25 \times 10^{-7}$ | $1.07 \times 10^{-2}$ | $3.54 \times 10^{2}$ | 1 |
| *D* | $6.96 \times 10^{5}$ | 2.59 | $2.37 \times 10^{-7}$ | $1.65 \times 10^{-1}$ | $1.45 \times 10^{1}$ | This work |
| *F* | $7.16 \times 10^{5}$ | 2.35 | $3.95 \times 10^{-7}$ | $2.83 \times 10^{-1}$ | $9.62 \times 10^{0}$ | This work |
| *G* | $9.65 \times 10^{5}$ | 2.52 | $2.30 \times 10^{-7}$ | $2.22 \times 10^{-1}$ | $1.11 \times 10^{1}$ | This work |
| *H* | $1.86 \times 10^{6}$ | 2.28 | $1.65 \times 10^{-7}$ | $3.07 \times 10^{-1}$ | $8.77 \times 10^{0}$ | This work |
| *J* | $2.79 \times 10^{6}$ | 2.44 | $1.97 \times 10^{-7}$ | $5.55 \times 10^{-1}$ | $4.58 \times 10^{1}$ | This work |

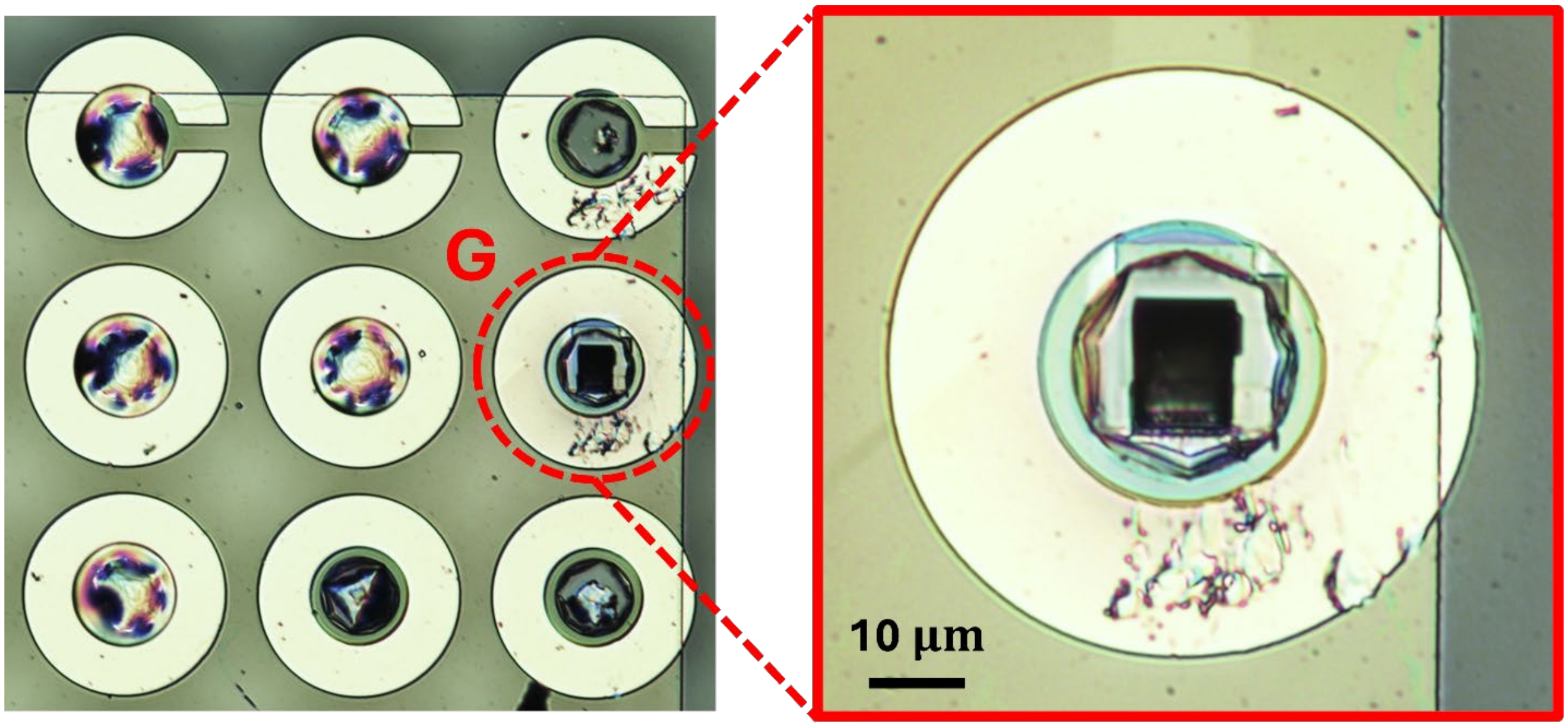

***Fig. S11.*** *Preparation of the scanning transmission electron microscopy (STEM) lamella from the grafted diamond/GaN p-n diode. Optical microscopy image of the fabricated diode array (left), with device G highlighted by the red dashed circle. The enlarged image (right) shows the region of device G prepared by focused ion beam (FIB) milling for cross-sectional STEM analysis of the diamond/GaN heterointerface beneath the anode.*

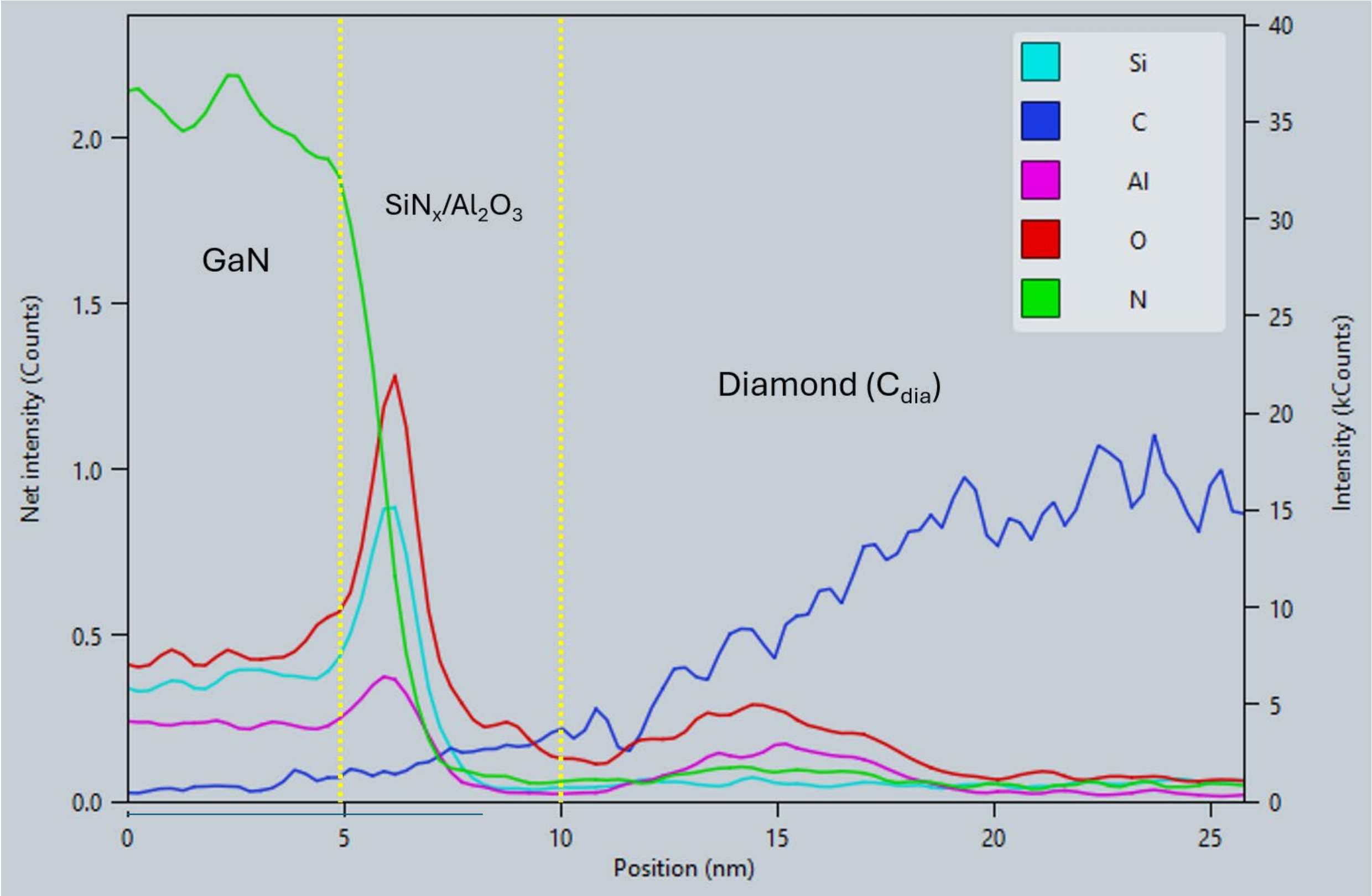

***Fig. S12.*** *Elemental line profiles of Si, C, Al, O, and N extracted from the energy-dispersive X-ray spectroscopy (EDS) mapping across the diamond/GaN heterointerface shown in Fig. 3(d). The yellow dashed lines indicate the approximate boundaries of the $SiN_x/Al_2O_3$ interfacial region, as inferred from the elemental distributions and the transitions between the GaN and diamond layers.*

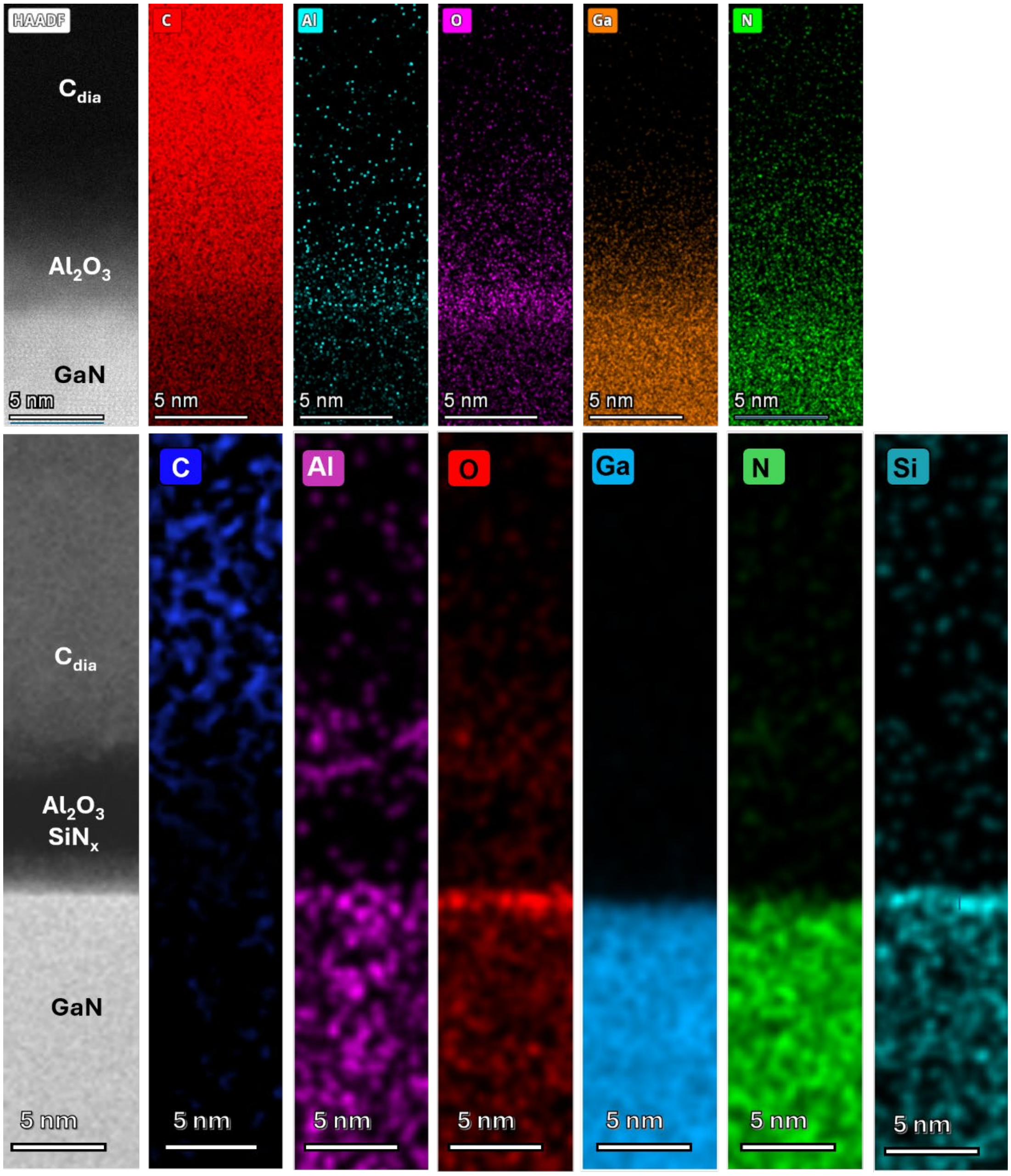

***Fig. S13.*** *Comparison of STEM-EDS elemental mapping of the grafted diamond/GaN heterointerfaces between our previous work[1] and this study. (a) High-angle annular dark-field scanning transmission electron microscopy (HAADF-STEM) image and corresponding EDS elemental maps of C, Al, O, Ga, and N from our previous work.[1] (b) Enlarged HAADF-STEM image and corresponding EDS elemental maps of C, Al, O, Ga, N, and Si from Fig. 3(d) of the present study, displayed at the same scale as in (a). The previous heterointerface exhibits substantial elemental intermixing, including overlapping C, Ga, and N distributions and broader Al and O distributions. In contrast, the present heterointerface shows more clearly separated C and Ga/N distributions, with negligible elemental intermixing across the interface.*

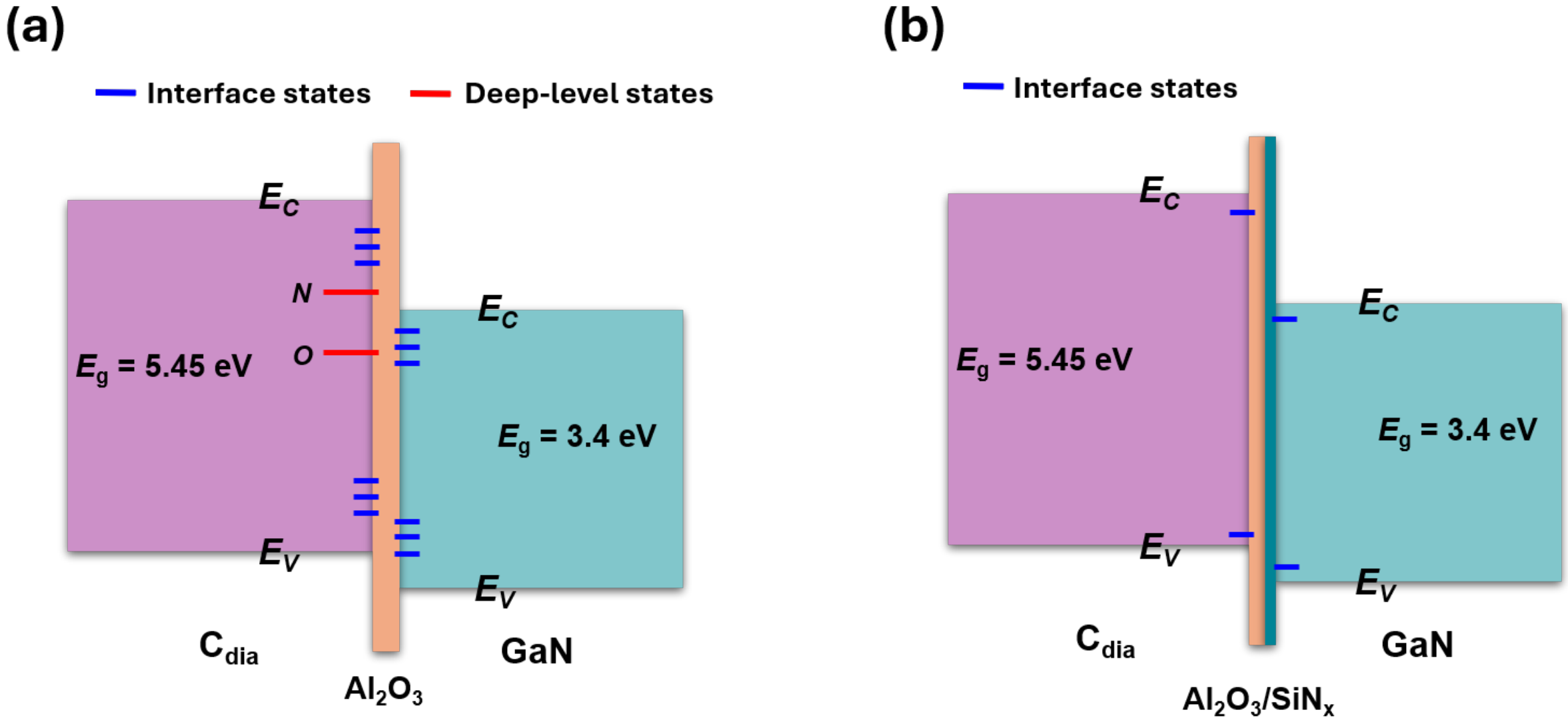

***Fig. S14.*** *Schematic illustration of potential defect-related energy levels in the grafted diamond/GaN heterostructures. (a) Our previous work[1], illustrating possible O- and N-related deep-level defect states within the diamond bandgap associated with substantial elemental intermixing. (b) The present work, illustrating a potentially reduced density of defect-related states due to better surface passivation and elimination of elemental intermixing at the diamond/GaN heterointerface enabled by the $SiN_x/Al_2O_3$ dual interfacial layers.*

## Interface state density ($D_{it}$) calculation

The interface trap density ($D_{it}$) was estimated using Equations (1) and (2) [2,3]. Here, $C_{LF}$ and $C_{HF}$ are the capacitances measured at a low (10 kHz) and a high (2 MHz) frequency over a voltage range of −4 to +1 V. The parameters q, A, and $C_{ox}$ denote the elementary charge, device area, and interfacial dielectric capacitance. It should be noted that the interfacial layer between diamond and GaN consists of an intermixed $SiN_x$/$Al_2O_3$ layer, with an estimated final diffused thickness ($t_d$) of approximately 5-8 nm, as determined from the EDS elemental line profiles across the diamond/GaN heterointerface shown in Fig. S12. The interfacial dielectric capacitance ($C_d$) was estimated using an effective relative permittivity ($\varepsilon_{r,eff}$) based on the reported dielectric constants of ALD-grown $Al_2O_3$ ($\varepsilon_{Al2O3} = 6.74$)[4,5] and $SiN_x$ ($\varepsilon_{SiNx} = 4.71$)[6].

$$D_{it} = \frac{1}{qA}\left[\left(\frac{1}{C_{LF}} - \frac{1}{C_d}\right)^{-1} - \left(\frac{1}{C_{HF}} - \frac{1}{C_d}\right)^{-1}\right] \qquad (1)$$

$$\mathrm{C_d} = \frac{\varepsilon_0 \cdot \varepsilon_{\mathrm{r,eff}}}{\mathrm{t_d}} \cdot \mathrm{A} \qquad (2)$$

$$\varepsilon_{\mathrm{r,eff}} = \frac{\varepsilon_{\mathrm{Al2O3}} + \varepsilon_{\mathrm{SiNx}}}{2} \qquad (3)$$